\documentclass[11pt,letterpaper]{article}
\usepackage[T1]{fontenc}
\usepackage{lmodern}
\usepackage{graphicx}
\usepackage{amsmath,amssymb,mathrsfs,booktabs,array,enumitem,xcolor,microtype}
\usepackage[margin=1in]{geometry}
\usepackage[articletitle=true,chaptertitle=true,doi=true,super=true,maxauthors=999,biblabel=brackets]{achemso}
\usepackage{setspace}
\usepackage[font=small,labelfont=bf,labelsep=period,justification=justified,singlelinecheck=false]{caption}
\usepackage[hidelinks,pdftitle={Analytic Nuclear Gradients for Doubles Connected Moments},pdfauthor={Yufei Bu, Chongxiao Zhao, TianZong Mao, Wenjie Dou}]{hyperref}
\usepackage{bookmark}
\usepackage[section]{placeins}
\numberwithin{equation}{section}
\allowdisplaybreaks[2]
\setlist{nosep,leftmargin=*}
\newcommand{\Ec}{E_{\mathrm{corr}}}
\newcommand{\EHF}{E_{\mathrm{HF}}}
\newcommand{\EDCM}{E_{\mathrm{DCM}}}
\newcommand{\dd}{\mathrm{d}}

\newcommand{\sym}{\operatorname{sym}}
\newcommand{\calL}{\mathcal{L}}
\newcommand{\ip}[2]{\left\langle #1,#2\right\rangle_F}

\title{Analytic Nuclear Gradients for RI-Doubles Connected Moments: Backward Differentiation, an Orbital Z-Vector, and Lanczos Projection}
\newcommand{\JCTCAuthors}{%
  \begin{minipage}{0.965\textwidth}
    \centering
    \large Yufei Bu\textsuperscript{1}, Chongxiao Zhao\textsuperscript{1,2}, TianZong Mao\textsuperscript{3}, Wenjie Dou\textsuperscript{1,2,3,4,*}\par
    \vspace{0.75em}
    \small\setstretch{1.02}%
    \textsuperscript{1}Department of Chemistry, School of Science, Westlake University,\\
    Hangzhou, Zhejiang 310024, China\par\smallskip
    \textsuperscript{2}Institute of Natural Sciences, Westlake Institute for Advanced Study,\\
    Hangzhou, Zhejiang 310024, China\par\smallskip
    \textsuperscript{3}Department of Physics, School of Science, Westlake University,\\
    Hangzhou, Zhejiang 310024, China\par\smallskip
    \textsuperscript{4}Key Laboratory for Quantum Materials of Zhejiang Province, Department of Physics,\\
    School of Science and Research Center for Industries of the Future,\\
    Westlake University, Hangzhou, Zhejiang 310030, China\par\medskip
    \textsuperscript{*}Corresponding author: \href{mailto:douwenjie@westlake.edu.cn}{douwenjie@westlake.edu.cn}
  \end{minipage}%
}
\author{\JCTCAuthors}
\date{}

\begin{document}
\maketitle
\begin{abstract}
Analytic nuclear gradients provide the forces needed to optimize molecular geometries. We derive and implement analytic nuclear gradients of the resolution-of-the-identity doubles connected moments (RI-DCM) energy for molecular geometry optimization. The gradient includes the response of the auxiliary Coulomb metric and of the Hartree--Fock orbitals. For a fixed geometry and DCM order, backward differentiation yields the integral and orbital-energy adjoints required by all Cartesian components in one reverse pass through the doubles recursion, and a single orbital Z-vector solve accounts for the occupied--virtual orbital response. To reduce ill-conditioning of the moment system built from nearly linearly dependent power vectors at high orders, we project the doubles operator onto a fully reorthogonalized Lanczos basis of the same Krylov subspace. The gradient includes the nuclear-coordinate dependence of this basis, evaluated on smooth branches of fixed Krylov rank with a nonsingular projected operator. For one selected Cartesian component in each of eight molecules, the backward Lanczos gradient agrees with the independently differentiated forward gradient to the reported precision. The eight components with available central energy differences agree with the backward gradients within $4\times10^{-7}$ hartree/bohr in magnitude.
\end{abstract}

\section{Introduction}
Nuclear gradients are central to the prediction of equilibrium molecular structures. The negative gradient of the total energy with respect to the nuclear coordinates gives the force on each nucleus. Geometry optimization algorithms use these forces to guide successive changes in molecular geometry toward a local minimum on the potential energy surface~\cite{pulay1969,wang2016}. Because each step requires a new gradient, the cost of evaluating nuclear gradients largely determines whether geometry optimization is practical at a given level of electronic structure theory.

Efficient gradient algorithms avoid solving separate electronic response equations for every nuclear coordinate. In Hartree--Fock (HF) and Kohn--Sham theories, orbital stationarity eliminates explicit derivatives of orbital rotations~\cite{pulay1969,pople1979,pople1992ks,wang2002dftgrad}. For second-order M{\o}ller--Plesset perturbation theory (MP2), a single Z-vector solve accounts for orbital response across all nuclear coordinates~\cite{handy1984}. Lagrangian formulations treat the response of cluster amplitudes in coupled-cluster singles and doubles (CCSD)~\cite{scheiner1987,salter1989} and of reference coefficients in complete active space second-order perturbation theory~\cite{gyorffy2013caspt2,macleod2015caspt2}. Analytic nuclear forces have also been evaluated within full configuration interaction quantum Monte Carlo (FCIQMC) using stochastically sampled one- and two-particle reduced density matrices~\cite{thomas2015fciqmcforces}. Automatic differentiation of the energy algorithm has also enabled geometry optimization with local natural orbital CCSD(T)~\cite{zhang2024lnocc}.

For the connected moments expansion (CMX)~\cite{cioslowski1987}, the quantities to differentiate are the cumulants of the Hamiltonian in a reference state. These connected moments determine the short-time expansion of the imaginary-time projected energy~\cite{horn1984}. CMX uses a finite set of moments to estimate the long-time limit, which equals the ground-state energy for a reference with nonzero ground-state overlap. Increasing the order does not guarantee convergence to this limit~\cite{knowles1987,amore2012cmx}. In the formulation of Knowles~\cite{knowles1987}, a symmetric linear system of dimension $N-1$ yields the CMX($N$) correlation energy from the first $2N-1$ connected moments. By symmetry, the same solution determines the derivative of the energy with respect to each moment.

Early molecular applications of CMX(2) examined correlation energies and equilibrium geometries~\cite{cioslowski1987molecules}. Extending these calculations to higher orders is costly. At CMX(3), evaluating the fifth connected moment for an HF reference scales as the eighth power of system size~\cite{ganoe2023}. By restricting intermediate excitations to doubles, Ganoe and Head-Gordon reduced this scaling to the sixth power at any fixed order~\cite{ganoe2023,ganoe2023thesis}. Their doubles connected moments (DCM) approximation with HF orbitals gave smaller overall correlation-energy errors than MP2 or coupled-cluster doubles on the G1 test set in cc-pVDZ~\cite{ganoe2023}. Zhao and co-workers further reduced the cost of DCM energy calculations using a stochastic resolution of the identity~\cite{zhao2026sridcm}. Neither the original DCM formulation nor its stochastic extension provided analytic nuclear gradients for geometry optimization.

Two challenges complicate the development of analytic DCM gradients. First, direct differentiation of the doubles recursion requires a separate propagation for each nuclear coordinate, leading to substantial computational overhead. Second, the moment matrix becomes increasingly ill-conditioned at high orders, potentially compromising the numerical stability of the gradients.~\cite{ganoe2023,golub2010}.

Here we derive and implement analytic nuclear gradients for the doubles connected moments method using a deterministic resolution of the identity (RI-DCM). The energy derivatives with respect to the moments serve as weights in a single backward pass through the recursion~\cite{griewank2008,giles2008}. One orbital Z-vector solve then accounts for the occupied--virtual response across all Cartesian components. To improve numerical stability, we construct a fully reorthogonalized Lanczos basis~\cite{lanczos1950,golub2010} and include its nuclear response~\cite{kramer2024gradients}. We validate selected gradient components, examine stability with increasing order, and measure computational cost for hydrogen chains. Bond-stretch scans and geometry optimizations reveal how differences between RI-DCM and CCSD forces~\cite{purvis1982,scheiner1987} near equilibrium translate into shifts in predicted bond lengths.

\section{Theory}
\label{sec:theory}

\subsection{RI-DCM energy and moments}
\label{sec:energy}
\label{sec:ri}
We assume a real restricted Hartree--Fock (RHF) reference without frozen orbitals, a positive-definite untruncated auxiliary Coulomb metric, a nonsingular occupied--virtual CPHF operator, and nonvanishing within-block orbital-energy gaps in the canonical expressions. In Coulomb-metric RI~\cite{whitten1973,dunlap1979,vahtras1993}, let $A_{Q,\mu\nu}=(\mu\nu|Q)$ denote the atomic-orbital (AO) three-center integrals and let $V_{PQ}=(P|Q)$ denote the auxiliary Coulomb metric. The RI factors are
\begin{equation}
 W=V^{-1/2},\qquad A_{Q,pq}=\sum_{\mu\nu}C_{\mu p}C_{\nu q}A_{Q,\mu\nu},\qquad B=WA,
 \label{eq:B}
\end{equation}
where $C$ is the matrix of reference molecular-orbital (MO) coefficients. In spin-orbital notation,
\begin{equation}
 (pr|qs)_{\mathrm{RI}}=\sum_Q B_{Q,pr}B_{Q,qs},\qquad g_{pqrs}^{\mathrm{RI}}=\sum_Q \left(B_{Q,pr}B_{Q,qs}-B_{Q,ps}B_{Q,qr}\right).
 \label{eq:ri_eri}
\end{equation}
A factor $B_{Q,pq}$ vanishes when $p$ and $q$ have different spins.

The doubles intermediates start from the antisymmetrized integral tensor $g_{\mathrm d}=(g_{ijab}^{\mathrm{RI}})$ and satisfy
\begin{equation}
 T^{(1)}=g_{\mathrm d},\qquad T^{(n+1)}=\calL T^{(n)}.
 \label{eq:recursion}
\end{equation}
Here $i,j,k,l$ are occupied indices and $a,b,c,d$ are virtual indices. In the canonical spin-orbital basis, the doubles operator is~\cite{ganoe2023}
\begin{align}
 (\calL T)_{ijab}
 &=-\Delta_{ij}^{ab}T_{ijab}
   +\frac12\sum_{cd}g_{abcd}T_{ijcd}
   +\frac12\sum_{kl}g_{ijkl}T_{klab}\nonumber\\
 &\quad+P(ij)P(ab)\sum_{kc}g_{kbjc}T_{ikca}
 \label{eq:L}
\end{align}
where $g_{pqrs}$ denotes $g_{pqrs}^{\mathrm{RI}}$, $\Delta_{ij}^{ab}=\epsilon_i+\epsilon_j-\epsilon_a-\epsilon_b$, and $P(ij)$ and $P(ab)$ antisymmetrize their respective index pairs. With $\ip{A}{B}$ the unweighted Frobenius product, the approximate connected moments are
\begin{align}
 J_{2n}&=\tfrac14\ip{T^{(n)}}{T^{(n)}},
 \label{eq:even}\\
 J_{2n+1}&=\tfrac14\ip{T^{(n+1)}}{T^{(n)}} .
 \label{eq:odd}
\end{align}
The factor $1/4$ accounts for summing over ordered pairs of occupied and virtual indices. At DCM order $N\geq2$, set $r=N-1$, $\gamma_k=J_{k+1}$, and $M_{ij}=J_{i+j+1}$ for $i,j,k=1,\ldots,r$ in the moment system. The total energy is
\begin{equation}
 \EDCM=\EHF+\Ec,\qquad \Ec=-\boldsymbol\gamma^T\mathbf v,\qquad \mathbf M\mathbf v=\boldsymbol\gamma .
 \label{eq:dcm_energy}
\end{equation}
Here $\EHF$ includes nuclear repulsion. The energy requires moments through $J_{2N-1}$ and doubles intermediates through $T^{(N)}$. Appendix~\ref{app:cmx} relates this energy expression to the original CMX and explains why the numerical scaling of the recursion cancels from the analytic gradient.

\subsection{Forward differentiation}
\label{sec:det_grad}
At a fixed order $N$, let $\mathbf v$ be the solution of the nonsingular moment system in Eq.~\eqref{eq:dcm_energy}. Its differential satisfies $\mathbf M\,\dd\mathbf v=\dd\boldsymbol\gamma-(\dd\mathbf M)\mathbf v$. Since $\mathbf M$ is symmetric, $\boldsymbol\gamma^T=\mathbf v^T\mathbf M$, which eliminates $\dd\mathbf v$ from the energy differential~\cite{giles2008}.
\begin{align}
 \dd\Ec
 &=-\dd\bigl(\boldsymbol\gamma^T\mathbf v\bigr)
  =-\mathbf v^T\dd\boldsymbol\gamma-\mathbf v^T\mathbf M\,\dd\mathbf v\nonumber\\
 &=-2\mathbf v^T\dd\boldsymbol\gamma+\mathbf v^T(\dd\mathbf M)\mathbf v
  =\sum_{m=2}^{2N-1}w_m\,\dd J_m .
 \label{eq:energy_diff}
\end{align}
Collecting the occurrences of $J_m$ in $\boldsymbol\gamma$ and $\mathbf M$ gives the coefficient of $\dd J_m$,
\begin{equation}
 w_m=-2\sum_{k=1}^{r}v_k\delta_{m,k+1}+\sum_{i,j=1}^{r}v_i v_j\delta_{m,i+j+1}, \qquad m=2,\ldots,2N-1,
 \label{eq:weights}
\end{equation}
where $\delta$ is the Kronecker delta. The weights $w_m$ are common to all gradient components at the given geometry and order.

Let a superscript $x$ denote a total derivative with respect to one nuclear coordinate. The CPHF equation~\eqref{eq:z_cphf} determines the occupied--virtual orbital response for this coordinate. With the orbital derivatives, the product rule for the three-index factors in Eq.~\eqref{eq:B} gives
\begin{equation}
 B^x=WA^x+W^xA,\qquad W^x=\mathscr D_W[V^x],
 \label{eq:Bx}
\end{equation}
where $A^x$ includes both the AO integral derivative and the MO coefficient response. The spectral derivative $\mathscr D_W$ and the explicit AO-to-MO derivative are given in Appendix~\ref{app:ri_cphf}. The resulting integral and orbital-energy derivatives enter $g_{\mathrm d}^{\,x}$ and $\calL^x$. The doubles response satisfies
\begin{align}
 T^{(1),x}&=g_{\mathrm d}^{\,x},
 \label{eq:initial_derivative}\\
 T^{(n+1),x}&=\calL T^{(n),x}+\calL^x T^{(n)}.
 \label{eq:forward_compact}
\end{align}
Differentiating the even and odd moment contractions gives
\begin{align}
 J_{2n}^x&=\frac12\ip{T^{(n),x}}{T^{(n)}},\\
 J_{2n+1}^x&=\frac14\left(\ip{T^{(n+1),x}}{T^{(n)}}+\ip{T^{(n+1)}}{T^{(n),x}}\right)
 \label{eq:moment_forward}
\end{align}
The total gradient is then
\begin{equation}
 \EDCM^x=\EHF^x+\sum_{m=2}^{2N-1}w_m J_m^x .
 \label{eq:total_gradient}
\end{equation}
The undifferentiated $T^{(n)}$ and the weights in Eq.~\eqref{eq:weights} are available for all coordinates. The calculation of each component requires a separate orbital response and propagation of $T^{(n),x}$. Appendix~\ref{app:doubles} gives the index form of the doubles derivative recursion.

\subsection{Backward differentiation}
\label{sec:selected_reverse}
For a single $\Ec$ at order $N$, we apply the chain rule in reverse, starting from the weights $w_m$ in Eq.~\eqref{eq:energy_diff}. This propagates the energy derivative from the moments back to the integrals and orbital energies. One backward pass gives the corresponding adjoints for all nuclear coordinates~\cite{griewank2008,giles2008}.

We denote the coefficient of a variation $\dd A$ in the energy differential by $\bar A$ and write its contribution as $\ip{\bar A}{\dd A}$. At the reference geometry, we compute $T^{(1)},\ldots,T^{(N)}$ and solve Eq.~\eqref{eq:dcm_energy} to obtain the weights $w_m$ in Eq.~\eqref{eq:weights}. The terms $w_m\,\dd J_m$ associated with $J_{2n}$, $J_{2n-1}$, and $J_{2n+1}$ give the direct contribution to the adjoint of $T^{(n)}$,
\begin{equation}
 \sigma^{(n)}=\tfrac12 w_{2n}T^{(n)}+\tfrac14 w_{2n-1}T^{(n-1)}+\tfrac14 w_{2n+1}T^{(n+1)} .
 \label{eq:adjoint_seed}
\end{equation}
Terms involving absent states or moments are omitted. In particular, $T^{(N)}$ enters only through $J_{2N-1}$, so the terminal adjoint is $\bar T^{(N)}=\sigma^{(N)}=\tfrac14 w_{2N-1}T^{(N-1)}$.

A change to $T^{(n)}$ also changes $T^{(n+1)}$ through $\calL$. The accumulated state adjoint therefore satisfies
\begin{equation}
 \bar T^{(n)}=\sigma^{(n)}+\calL^\dagger\bar T^{(n+1)}, \qquad n=N-1,\ldots,1 ,
 \label{eq:reverse_recursion}
\end{equation}
where $\ip{A}{\calL B}=\ip{\calL^\dagger A}{B}$. Differentiating $T^{(n+1)}=\calL T^{(n)}$ gives two terms. The term $\calL\,\dd T^{(n)}$ contributes $\calL^\dagger\bar T^{(n+1)}$ to $\bar T^{(n)}$, and the term $(\dd\calL)T^{(n)}$ contributes $\ip{\bar T^{(n+1)}}{(\dd\calL)T^{(n)}}$ to the energy differential. Summing the latter over all applications of $\calL$ and using $T^{(1)}=g_{\mathrm d}$ gives
\begin{equation}
 \dd\Ec=\ip{\bar T^{(1)}}{\dd g_{\mathrm d}}+\sum_{n=1}^{N-1}\ip{\bar T^{(n+1)}}{(\dd\calL)T^{(n)}} .
 \label{eq:reverse_differential}
\end{equation}
The first term accounts for the variation of the initial integral tensor. In each term of the sum, $\calL$ varies at fixed $T^{(n)}$.

For DCM(3),
\begin{equation}
 (w_2,w_3,w_4,w_5)=(-2v_1,\,-2v_2+v_1^2,\,2v_1v_2,\,v_2^2).
 \label{eq:weights_n3}
\end{equation}
The pass starts at $\bar T^{(3)}=\tfrac14 w_5T^{(2)}$. At the next step, $\bar T^{(2)}$ receives the direct contributions $\tfrac12w_4T^{(2)}+\tfrac14w_3T^{(1)}+\tfrac14w_5T^{(3)}$ and the propagated contribution $\calL^\dagger\bar T^{(3)}$. The term $\calL^\dagger\bar T^{(2)}$ then contributes to $\bar T^{(1)}$. This sweep accounts for both applications of $\calL$ and the derivative of the initial tensor.

Collecting the coefficients of the integral and orbital-energy variations in Eq.~\eqref{eq:reverse_differential} gives $\bar g$ and $\bar\epsilon$. The correlation-energy derivative is
\begin{equation}
 \Ec^x=\sum_{pqrs}\bar g_{pqrs}g_{pqrs}^x+\sum_p\bar\epsilon_p\epsilon_p^x .
 \label{eq:reverse_final}
\end{equation}
Applying the product rule to Eq.~\eqref{eq:ri_eri} transfers the four-index integral adjoint $\bar g$ to the RI factors $B$. Reversing $B=WA$ and using the self-adjoint spectral derivative of $W$ gives
\begin{equation}
 \bar A=W^T\bar B,\qquad \bar W=\bar B A^T,\qquad \bar V=\mathscr D_W[\sym(\bar W)]
 \label{eq:ri_pullback}
\end{equation}
Here $\sym(X)=(X+X^T)/2$. Reversing the AO-to-MO transformation gives the adjoints of the AO integrals and the MO coefficients (Appendices~\ref{app:doubles} and~\ref{app:ri_cphf}). For a given geometry and order, one backward pass provides the adjoints for contracting the integral and metric derivatives of every nuclear coordinate. Changing the target order changes $w_m$ and requires another backward pass. The undifferentiated doubles tensors can be reused through the highest available order. The remaining orbital contribution follows from a Z-vector equation.

\subsubsection{Orbital relaxation and the Z-vector}
\label{sec:zvector}
The doubles adjoints determine the dependence of the correlation energy on the reference orbitals. The occupied--virtual response enters the gradient through one contraction, which can be evaluated without solving the CPHF equation separately for each coordinate. In real RHF spatial orbitals, write $C^x=CU^x$ and let $S$ denote the AO overlap matrix. The response $U^x$ consists of an overlap contribution and an antisymmetric rotation,
\begin{equation}
 s^x=C^TS^xC,\qquad U^x=\kappa^x-\tfrac12s^x,\qquad (\kappa^x)^T=-\kappa^x
 \label{eq:z_transport}
\end{equation}
Let $P=C_oC_o^T$ be the one-spin density, where $C_o$ and $C_v$ contain the occupied and virtual orbital coefficients, respectively. The Fock response uses $\mathcal G[D]=2J[D]-K[D]$, where $J[D]$ and $K[D]$ are the Coulomb and exchange matrices. Let $k$ denote a virtual--occupied block of rotation amplitudes and let $\kappa_{vo}^x$ be that block of $\kappa^x$. The corresponding density variation is $\delta P[k]=C_vkC_o^T+C_ok^TC_v^T$. The overlap contribution $P_s^x$ is defined in Eq.~\eqref{eq:z_density_transport}. The Fock derivative and CPHF right-hand side are
\begin{align}
 f_0^x&=C^T\{h^x+\mathcal G^x[P]+\mathcal G[P_s^x]\}C,\nonumber\\
 f^x&=C^TF^xC=f_0^x+C^T\mathcal G[\delta P[\kappa_{vo}^x]]C,\label{eq:z_fock_derivative}\\
 b^x_{ai}&=(f_0^x)_{ai}-\tfrac12(\epsilon_a+\epsilon_i)s^x_{ai}
 \label{eq:z_rhs}
\end{align}
where $h$ is the one-electron Hamiltonian and $\mathcal G^x[P]$ is the explicit integral derivative at fixed $P$. The coordinate CPHF equation is
\begin{equation}
 \mathbf A\kappa_{vo}^x=-b^x,\qquad (\mathbf A k)_{ai}=(\epsilon_a-\epsilon_i)k_{ai}+\bigl(C_v^T\mathcal G[\delta P[k]]C_o\bigr)_{ai}
 \label{eq:z_cphf}
\end{equation}
After the same-block rotations and orbital-energy responses have been expressed in terms of the Fock and overlap derivatives, the RI and orbital adjoints give
\begin{align}
 \Ec^x&=e_{\mathrm{int}}^x+\ip{Q}{f_0^x}+\ip{H^{(0)}}{s^x}+\ip{\eta}{\kappa_{vo}^x},\label{eq:z_gradient_rotated}\\
 \eta_{ai}&=R_{ai}-R_{ia}+2\bigl(C_v^T\mathcal G[CQC^T]C_o\bigr)_{ai}
 \label{eq:z_eta}
\end{align}
Here $R=C^T\bar C$, and $Q$ and $H^{(0)}$ collect the orbital-energy, canonicalization, and overlap terms defined in Appendix~\ref{app:zvector}. The quantity $e_{\mathrm{int}}^x$ is the explicit AO three-center and metric contribution in Eq.~\eqref{eq:z_primitive_diff}. Solving the orbital adjoint equation
\begin{equation}
 \mathbf A^Tz=-\eta
 \label{eq:z_equation}
\end{equation}
once per geometry and selected energy gives~\cite{handy1984,salter1989}
\begin{equation}
 \ip{\eta}{\kappa_{vo}^x}=-\ip{z}{\mathbf A\kappa_{vo}^x}=\ip{z}{b^x} .
 \label{eq:z_sign_identity}
\end{equation}
Substituting Eq.~\eqref{eq:z_sign_identity} into Eq.~\eqref{eq:z_gradient_rotated} gives the correlation gradient in terms of the explicit derivatives for coordinate $x$ and the same $z$ for all coordinates,
\begin{equation}
 \Ec^x=e_{\mathrm{int}}^x+\ip{Q}{f_0^x}+\ip{H^{(0)}}{s^x}+\ip{z}{b^x}.
 \label{eq:z_gradient_compact}
\end{equation}
Appendix~\ref{app:zvector} gives the equivalent relaxed-density expression for the total gradient.

\subsection{Lanczos projection}
\label{sec:lanczos}
Both differentiation routes use $\mathbf v$ from the same moment equation. For the self-adjoint doubles operator, the definitions of the moments give
\begin{equation*}
 \gamma_i=\tfrac14\ip{T^{(i)}}{g_{\mathrm d}},\qquad M_{ij}=\tfrac14\ip{T^{(i)}}{\calL T^{(j)}}, \qquad i,j=1,\ldots,r .
\end{equation*}
The tensors $T^{(1)},\ldots,T^{(r)}$ are successive powers of $\calL$ applied to $g_{\mathrm d}$. At higher orders these tensors become nearly linearly dependent, so the moment system amplifies roundoff in the moments and in the weights $w_m$ used by both gradients.

The moment equation is the Galerkin projection of $\calL y=g_{\mathrm d}$ onto the Krylov subspace
\[
 \mathcal K_r=\operatorname{span}\{g_{\mathrm d},\calL g_{\mathrm d}, \ldots,\calL^{r-1}g_{\mathrm d}\}.
\]
Appendix~\ref{app:lanczos} derives this relation. Lanczos iteration constructs an orthonormal basis $\mathcal Q=[q_1,\ldots,q_r]$ of the same subspace~\cite{lanczos1950,golub2010}. With $y=\mathcal Q u$, the projected equation and energy are
\begin{equation}
 \mathbf K=\mathcal Q^T\calL\mathcal Q,\qquad \mathbf b=\mathcal Q^Tg_{\mathrm d},\qquad \mathbf K u=\mathbf b,\qquad \Ec=-\tfrac14\mathbf b^Tu .
 \label{eq:lanczos_energy}
\end{equation}
When the power basis has full rank and $\mathbf K$ is nonsingular, this change of basis preserves the finite-order energy. Full reorthogonalization mitigates the numerical effects of near-linear dependence in the power basis.

For a nonzero initial tensor, we set $q_1=g_{\mathrm d}/\|g_{\mathrm d}\|_F$. At step $k=1,\ldots,r-1$, we form $v=\calL q_k$ and apply two modified Gram--Schmidt passes over $j=1,\ldots,k$ to maintain orthogonality~\cite{paige1976,parlett1979,simon1984}. In each pass, the update is
\begin{equation}
 h=\ip{q_j}{v},\qquad v\leftarrow v-hq_j
 \label{eq:lanczos_mgs}
\end{equation}
The second pass starts from the residual left by the first. Normalization of the final residual gives the next basis vector,
\begin{equation}
 \beta=\|v\|_F,\qquad q_{k+1}=v/\beta ,
 \label{eq:lanczos_normalize}
\end{equation}
and a vanishing residual terminates the construction. We form the projected matrix from the symmetrized elements of $\calL$,
\begin{equation}
 K_{jk}=\tfrac12\bigl(\ip{q_j}{\calL q_k}+\ip{\calL q_j}{q_k}\bigr)
 \label{eq:lanczos_full_projection}
\end{equation}
We differentiate on a smooth branch of fixed Krylov rank with nonsingular $\mathbf K$. In forward differentiation, we obtain $\mathcal Q^x$ by differentiating both orthogonalization passes and each normalization. The derivatives enter the projected equation through
\begin{align}
 {\mathbf b}^x&=(\mathcal Q^x)^Tg_{\mathrm d}+\mathcal Q^Tg_{\mathrm d}^{\,x},\nonumber\\
 \mathbf K^x&=\sym\bigl[(\mathcal Q^x)^T\calL\mathcal Q+\mathcal Q^T\calL^x\mathcal Q+\mathcal Q^T\calL\mathcal Q^x\bigr]
 \label{eq:lanczos_projected_tangent}
\end{align}
Differentiating the projected solve and eliminating $u^x$ gives
\begin{equation}
 \Ec^x=-\tfrac12u^T\mathbf b^x+\tfrac14u^T\mathbf K^xu
 \label{eq:lanczos_forward_gradient}
\end{equation}
For backward differentiation, the coefficients of $\dd\mathbf b$ and $\dd\mathbf K$ in the energy differential give the adjoints
\begin{equation}
 \bar{\mathbf b}=-\tfrac12u,\qquad \bar{\mathbf K}=\tfrac14uu^T .
 \label{eq:lanczos_seeds}
\end{equation}
Applying the chain rule to the definitions of $\mathbf b$ and $\mathbf K$ gives
\begin{align}
 \bar g_{\mathrm d}&\mathrel{+}=\mathcal Q\bar {\mathbf b},\nonumber\\
 \bar{\mathcal Q}&\mathrel{+}=g_{\mathrm d}\bar {\mathbf b}^T+\calL\mathcal Q(\bar{\mathbf K}+\bar{\mathbf K}^T),\nonumber\\
 \dd\Ec\big|_{\dd\calL}&=\sum_{jk}\bar K_{jk}\ip{q_j}{(\dd\calL)q_k}
 \label{eq:lanczos_projection_reverse}
\end{align}
The last line gives the contribution from differentiating $\calL$ at fixed $\mathcal Q$. Reversing the basis construction adds the contributions from the dependence of $\mathcal Q$ on $g_{\mathrm d}$ and $\calL$. The integral and orbital derivatives are then treated as in the backward power-moment gradient.

Writing $y=\mathcal Q u$ isolates the contribution from the variation of the basis in the energy differential,
\begin{equation}
 \dd\Ec=-\tfrac12\ip{y}{\dd g_{\mathrm d}}+\tfrac14\ip{y}{(\dd\calL)y}-\tfrac12\ip{g_{\mathrm d}-\calL y}{(\dd\mathcal Q)u}
 \label{eq:lanczos_basis_response}
\end{equation}
The Galerkin residual $g_{\mathrm d}-\calL y$ is orthogonal to the current Krylov subspace. The variation $(\dd\mathcal Q)u$ generally has a component outside that subspace, so the last term need not vanish. Appendix~\ref{app:lanczos} gives the differentiation rules for the two Gram--Schmidt passes and the normalizations.

\section{Results and discussion}
\label{sec:results}
We performed the RI-DCM calculations with a development branch of Q-Chem~\cite{shao2015,epifanovsky2021}. Unless indicated otherwise, RI-DCM used the cc-pVDZ orbital basis~\cite{dunning1989,woon1993} and the RIMP2-cc-pVDZ auxiliary basis~\cite{weigend1998}. The hydrogen-chain scaling tests instead used STO-3G as the orbital basis and retained the same auxiliary basis. We obtained independent CCSD references with PySCF~\cite{sun2018,sun2020} using an RHF reference, spherical basis functions, conventional four-center integrals, and all-electron correlation. The standard maximum DCM order was 20, and the rescaling factor was $s=1.1$. The validation table lists the DCM order used for each selected component. In the structural comparisons below, DCM denotes the Lanczos-stabilized RI-DCM gradient; the power-moment representation is used in the validation of the backward and forward derivatives and in the wall-time comparison.

\subsection{Validation of Backward gradients}
Table~\ref{tab:gradient_routes} compares one Cartesian component per molecule at the same order in each representation. Appendix~\ref{app:validation_geometries} gives the geometries and defined axes. The finite-difference (FD) entries are central energy differences, $[E(x+h)-E(x-h)]/(2h)$, evaluated from stored displaced energies at $h=0.001\,a_0$.

For power moments, only the H$_2$ finite difference agrees with both analytic gradients at the displayed precision. The remaining seven selected components show large discrepancies between the central differences and the analytic values. In HCl and H$_2$S, the power-moment energy differences are substantially larger than either analytic gradient. These discrepancies are consistent with amplification of roundoff by near-linear dependence of the power vectors, so the FD values for these components are not used as reference derivatives.

For the Lanczos representation, forward and backward analytic values agree to the displayed precision for all eight selected components. For the eight components with finite-difference data, the backward gradient magnitudes differ from the central differences by at most $4\times10^{-7}$ hartree/bohr. In HCl, the selected hydrogen $z$ component has a signed analytic value of $-0.0052976$ hartree/bohr and a central difference of $-0.00529745$ hartree/bohr. Both displaced energies were available for this component.

\begin{table}[htbp]
\centering\small
\setlength{\tabcolsep}{4pt}
\caption{Magnitudes of selected total-gradient components in hartree/bohr, using cc-pVDZ (orbital basis) and RIMP2-cc-pVDZ (RI auxiliary basis). Components are given in the Q-Chem standard nuclear orientation (Appendix~\ref{app:validation_geometries}). F and B denote forward and backward analytic derivatives; FD is the central energy difference with $h=0.001\,a_0$.}
\label{tab:gradient_routes}
\begin{tabular}{@{}llrrrrrr@{}}
\toprule
 & & \multicolumn{3}{c}{Power moments} & \multicolumn{3}{c}{Lanczos}\\
\cmidrule(lr){3-5}\cmidrule(lr){6-8}
Molecule & Component & F & B & FD & F & B & FD\\
\midrule
$\mathrm{H_2}$    & $\mathrm{H}_1,z$ & 0.014654 & 0.014654 & 0.0146539 & 0.014654 & 0.014654 & 0.0146539\\
$\mathrm{H_2O}$   & $\mathrm{O},z$ & 0.035494 & 0.035641 & 0.0347438 & 0.035812 & 0.035812 & 0.035812\\
$\mathrm{HCl}$    & $\mathrm{H},z$ & 0.0081755 & 0.0070486 & 0.1298577 & 0.0052976 & 0.0052976 & 0.00529745\\
$\mathrm{CO_2}$   & $\mathrm{O}_1,z$ & 0.061514 & 0.060522 & 0.0859272 & 0.060896 & 0.060896 & 0.060896\\
$\mathrm{NH_3}$   & $\mathrm{N},y$ & 0.017942 & 0.018001 & 0.0211132 & 0.018105 & 0.018105 & 0.0181052\\
$\mathrm{BF}$     & $\mathrm{B},z$ & 0.02551 & 0.025519 & 0.0578079 & 0.027727 & 0.027727 & 0.0277269\\
$\mathrm{H_2S}$   & $\mathrm{S},z$ & 0.0084388 & 0.007941 & 0.2083624 & 0.010815 & 0.010815 & 0.0108146\\
$\mathrm{CH_2O}$  & $\mathrm{C},z$ & 0.012546 & 0.013428 & 0.0144989 & 0.015265 & 0.015265 & 0.0152653\\
\bottomrule
\end{tabular}
\end{table}

\subsection{Order dependence and Lanczos stability}
\begin{figure}[htbp]
\centering
\includegraphics[width=0.97\linewidth]{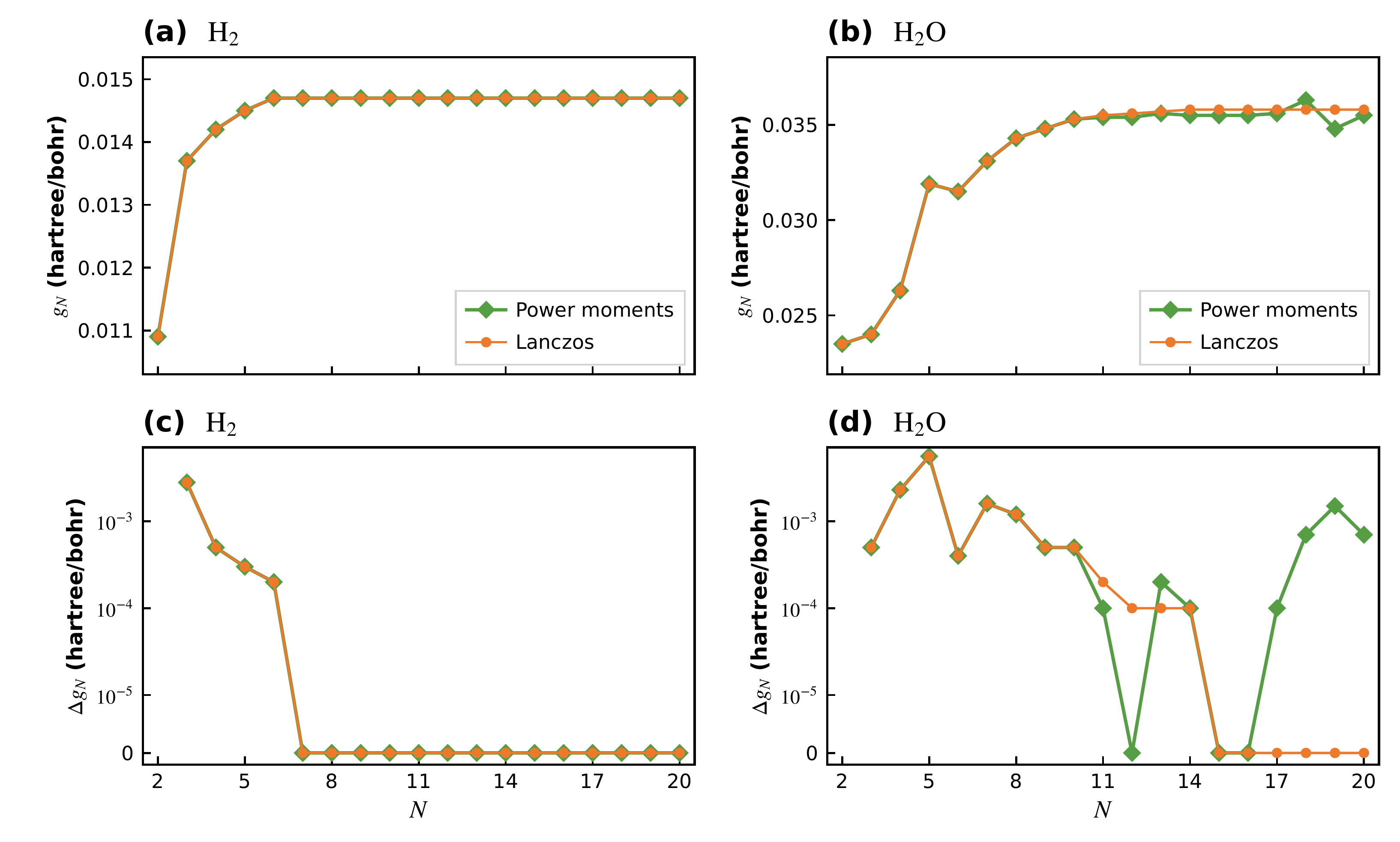}
\caption{Order dependence of the selected RI-DCM $z$ gradient components for H$_2$ (left column) and H$_2$O (right column), using cc-pVDZ orbitals and the RIMP2-cc-pVDZ auxiliary basis. Panels~(a) and (b) show the magnitudes $g_N$ for DCM orders $N=2,\ldots,20$, rounded to $10^{-4}$ hartree/bohr. Panels~(c) and (d) show $\Delta g_N=|g_N-g_{N-1}|$ for $N=3,\ldots,20$. The lower axes are logarithmic above $10^{-5}$ hartree/bohr and linear near zero.}
\label{fig:lanczos_convergence}
\end{figure}

Figure~\ref{fig:lanczos_convergence} compares the magnitudes of selected gradient components as a function of DCM order. For H$_2$, the power-moment and Lanczos sequences agree to all displayed digits and are stable from $N=6$ through $N=20$. For H$_2$O, both sequences initially increase. At $N=18$, $19$, and $20$, the power-moment values are $0.0363$, $0.0348$, and $0.0355$ hartree/bohr, respectively, whereas the Lanczos value remains $0.0358$ hartree/bohr from $N=14$ through $N=20$. Overall, Fig.~\ref{fig:lanczos_convergence} shows that, for the selected components, the Lanczos gradient reaches a stable value at a lower DCM order and is less sensitive to the expansion order than the power-moment gradient.

\subsection{Wall-time scaling on linear hydrogen chains}
\label{sec:hydrogen_chain_scaling}

\begin{figure}[htbp]
\centering
\includegraphics[width=\linewidth]{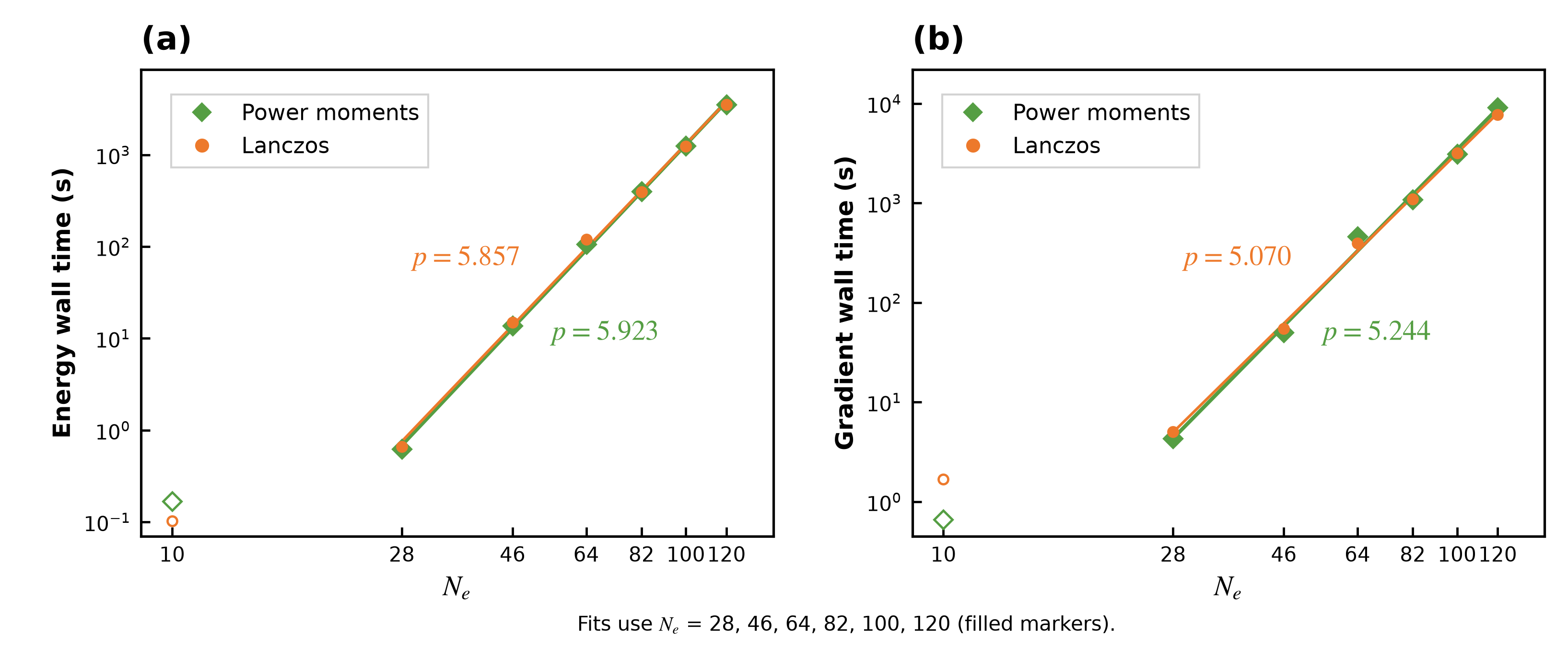}
\caption{RI-DCM wall times for (a) energy and (b) backward analytic nuclear gradient calculations on linear hydrogen chains with a nearest-neighbor spacing of $1.00$~\AA{}. All calculations used the STO-3G orbital basis, the RIMP2-cc-pVDZ auxiliary basis, and one thread at DCM order $N=6$.}
\label{fig:hydrogen_chain_scaling}
\end{figure}

Figure~\ref{fig:hydrogen_chain_scaling} compares the post-SCF RI-DCM wall times for energy and backward analytic nuclear gradient calculations in the power-moment and Lanczos representations. For these neutral hydrogen chains, the electron count $N_e$ equals the number of atoms. We fitted $t_{\mathrm{wall}}=A N_e^p$ by least squares in logarithmic coordinates over $N_e=28$, $46$, $64$, $82$, $100$, and $120$.

The fitted energy exponents are $5.923$ for power moments and $5.857$ for Lanczos, consistent with the $O(N_e^6)$ operation count of the dense doubles contractions along this chain series. The corresponding exponents for the backward-gradient wall time are $5.244$ and $5.070$. To locate the origin of the lower gradient exponents, we fitted the main stages separately. The undifferentiated doubles recursion, the moment or projected-matrix construction, and the energy solve together yield exponents of $6.111$ and $6.062$, while the reverse recursion yields $5.429$ and $5.090$, respectively.

Subtracting the combined energy-side time from the backward-gradient wall time gives fitted exponents of $4.975$ for power moments and $4.731$ for Lanczos. This remaining time consists of the reverse recursion and lower-order gradient work. In the Lanczos calculations, the reverse recursion accounts for $56.0\%$ of the remaining time at H$_{28}$ and $98.0\%$ at H$_{120}$. Because the lower-order work grows more slowly and contributes a larger fraction at shorter chains, the fitted exponent of the remaining time is lower than that of the reverse recursion alone. Consequently, the backward-gradient exponent falls between the energy-side and remaining-time exponents. At fixed DCM order, the leading dense contractions in the reverse recursion have an $O(N_e^6)$ operation count along this chain series. As these contractions dominate at larger $N_e$, the effective wall-time exponent approaches six.

At $N=6$, both representations apply the doubles operator five times in the undifferentiated recursion and perform five corresponding reverse steps. The Lanczos basis contains at most five vectors, so reorthogonalization and its differentiation contribute only lower-order work in this benchmark. The Lanczos gradient calculations took $17.2\%$ and $9.3\%$ longer for H$_{28}$ and H$_{46}$, respectively, and $14.0\%$ and $15.0\%$ less time for H$_{64}$ and H$_{120}$, relative to the power-moment calculations. For H$_{120}$, the largest stage-level difference is in the reverse recursion, which took $5530$~s with power moments and $3976$~s with Lanczos.

\subsection{Gradient profiles of \texorpdfstring{H$_2$ and H$_2$O}{H2 and H2O}}
\label{sec:gradient_profiles}
\begin{figure}[htbp]
\centering
\includegraphics[width=0.99\linewidth]{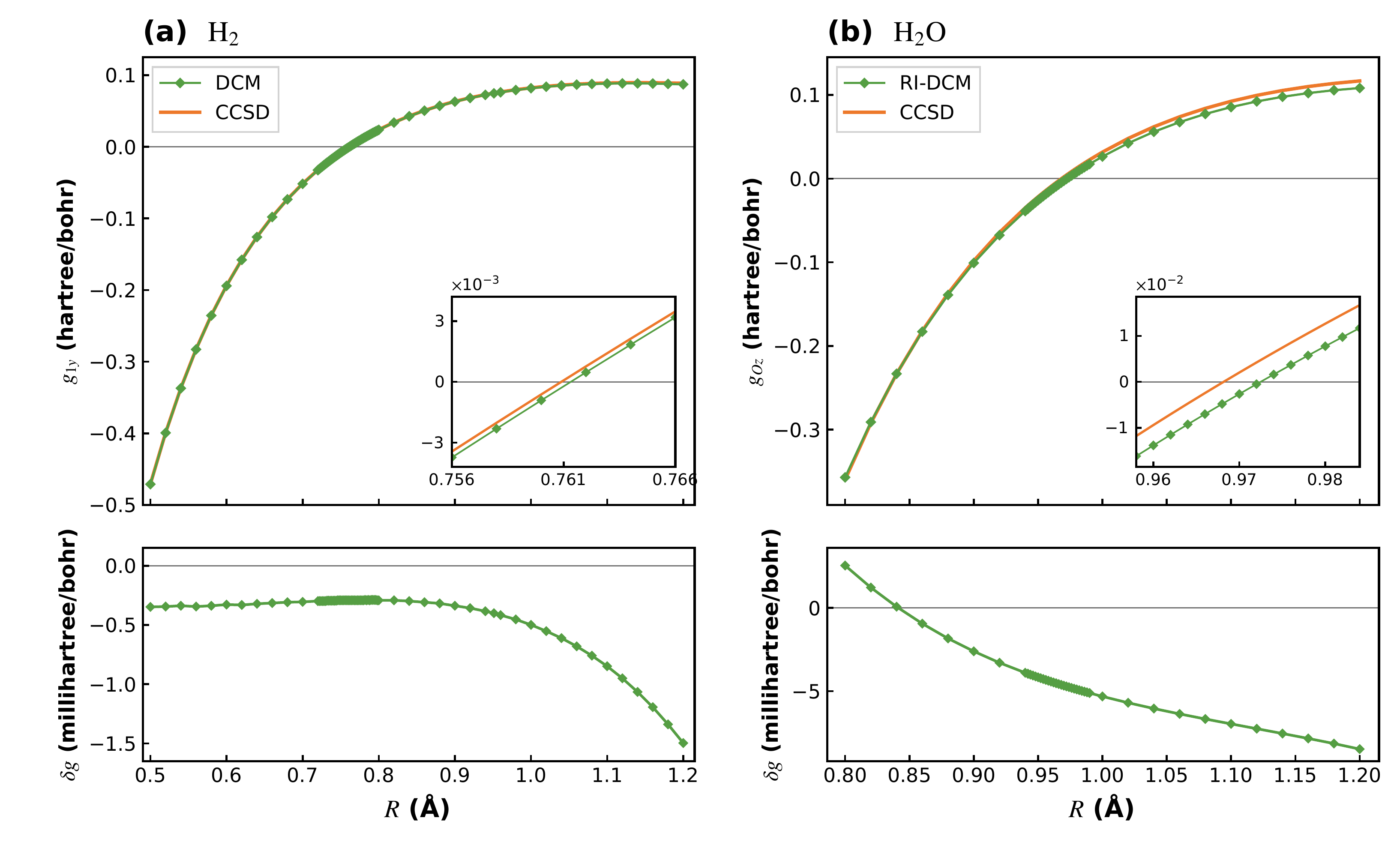}
\caption{Lanczos-stabilized RI-DCM and CCSD gradient scans for (a)~H$_2$ and (b)~H$_2$O. Both methods use cc-pVDZ orbitals; the RI-DCM auxiliary basis is RIMP2-cc-pVDZ, and CCSD uses conventional four-center integrals. The upper plots show the signed Cartesian components $g_{1y}$ and $g_{Oz}$, respectively, in hartree/bohr, with insets around their zero crossings. The lower plots show the corresponding signed differences $\delta g(R)=g^{\mathrm{DCM}}(R)-g^{\mathrm{CCSD}}(R)$ in millihartree/bohr.}
\label{fig:h2_gradient_scan}
\end{figure}

Figure~\ref{fig:h2_gradient_scan} compares Lanczos-stabilized RI-DCM and CCSD gradients along bond-stretching scans in cc-pVDZ. Panel~(a) shows $g_{1y}$ at 73 H--H distances from $0.50$ to $1.20$~\AA{}, with H$_1=(0,R,0)$ and H$_2=(0,0,0)$. Panel~(b) shows the oxygen component $g_{Oz}$ at 45 water geometries with equal O--H distances from $0.80$ to $1.20$~\AA{}. The H--O--H angle is fixed at $104.5^\circ$, with oxygen at the origin and hydrogens at $(0,\pm R\sin(\theta/2),-R\cos(\theta/2))$, where $\theta=104.5^\circ$.

For H$_2$, the derivative along the scan is $g_R=g_{1y}$. Linear interpolation between the points bracketing each zero gives $R_0^{\mathrm{DCM}}\simeq0.7613$~\AA{} and $R_0^{\mathrm{CCSD}}\simeq0.7609$~\AA{}. The displacement between these zeros follows from the local gradient offset. Define $\delta g_R(R)=g_R^{\mathrm{DCM}}(R)-g_R^{\mathrm{CCSD}}(R)$. A first-order expansion about a simple CCSD zero gives
\begin{equation}
 R_0^{\mathrm{DCM}}-R_0^{\mathrm{CCSD}}\simeq -\frac{\delta g_R(R_0^{\mathrm{CCSD}})}{\left.\dd g_R^{\mathrm{CCSD}}/\dd R\right|_{R_0^{\mathrm{CCSD}}}}.
 \label{eq:scan_root_shift}
\end{equation}
For H$_2$, the gradient offset near the CCSD zero is $-2.91\times10^{-4}$ hartree/bohr, and the CCSD slope estimated between $0.760$ and $0.762$~\AA{} is $0.692$ hartree/(bohr\,\AA{}). Equation~\eqref{eq:scan_root_shift} gives a shift of $+4.2\times10^{-4}$~\AA{}, consistent with the interpolated zeros.

For H$_2$O, the Lanczos-stabilized RI-DCM--CCSD difference in the oxygen component $g_{Oz}$ decreases from $+2.54\times10^{-3}$ hartree/bohr at $R=0.80$~\AA{} to $-8.48\times10^{-3}$ hartree/bohr at $R=1.20$~\AA{}. This Cartesian component alone does not define the stationary point along the symmetric stretch, because the oxygen remains fixed while both hydrogen atoms move. The stationary point is instead determined by the projected gradient. With $R$ expressed in bohr,
\begin{equation}
 g_R\equiv\left.\frac{\dd E}{\dd R}\right|_{\theta}=\sin\!\left(\frac{\theta}{2}\right)(g_{2y}-g_{3y})-\cos\!\left(\frac{\theta}{2}\right)(g_{2z}+g_{3z}),
 \label{eq:water_scan_projection}
\end{equation}
where indices~2 and~3 denote the hydrogen atoms. Linear interpolation of $g_R$ gives zeros at $0.96288$~\AA{} for DCM and $0.96309$~\AA{} for CCSD, with a signed DCM--CCSD shift of $-2.07\times10^{-4}$~\AA{}. Near the CCSD zero, the projected gradient offset is $+4.23\times10^{-4}$ hartree/bohr and the CCSD slope is approximately $2.05$ hartree/(bohr\,\AA{}). Equation~\eqref{eq:scan_root_shift} gives a shift of $-2.06\times10^{-4}$~\AA{}, close to the interpolated value.

\subsection{Optimized structures}
We optimized the Lanczos-stabilized RI-DCM structures with ASE~\cite{larsen2017}, supplying the DCM energy and gradient at each geometry. The CCSD optimizations used geomeTRIC~\cite{wang2016} through the PySCF energy and gradient interface.

For the eight selected bonds in Table~\ref{tab:dcm_ccsd_bond_lengths}, the mean absolute and root-mean-square DCM--CCSD differences are $0.85$ and $0.96$~m\AA{}, respectively. The largest absolute difference is $1.50$~m\AA{} for the S--H bond in H$_2$S. The mean signed difference is $+0.38$~m\AA{}. For H$_2$, the optimized difference of $0.40$~m\AA{} matches the shift inferred independently from the gradient scan.

\begin{table}[htbp]
\centering
\caption{Selected optimized bond lengths with the cc-pVDZ orbital basis. DCM denotes Lanczos-stabilized RI-DCM with the RIMP2-cc-pVDZ auxiliary basis. The CCSD references use conventional four-center integrals. The signed difference $\Delta r=r_{\mathrm{DCM}}-r_{\mathrm{CCSD}}$ is in m\AA{} ($10^{-3}$~\AA{}) and is calculated from the displayed bond lengths. For BF and $\mathrm{CH_2O}$, the bond lengths are given to $0.001$~\AA{}.}
\label{tab:dcm_ccsd_bond_lengths}
\begin{tabular}{@{}llrrr@{}}
\toprule
Molecule & Bond & $r_{\mathrm{DCM}}$ (\AA{}) & $r_{\mathrm{CCSD}}$ (\AA{}) & $\Delta r$ (m\AA{})\\
\midrule
$\mathrm{H_2}$   & H--H  & 0.7613 & 0.7609 & $+0.40$\\
$\mathrm{H_2O}$  & O--H  & 0.9651 & 0.9644 & $+0.70$\\
$\mathrm{HCl}$   & H--Cl & 1.2874 & 1.2874 & $ 0.00$\\
$\mathrm{CO_2}$  & C--O  & 1.1666 & 1.1675 & $-0.90$\\
$\mathrm{NH_3}$  & N--H  & 1.0259 & 1.0246 & $+1.30$\\
$\mathrm{BF}$    & B--F  & 1.2910  & 1.2920  & $-1.00$\\
$\mathrm{H_2S}$  & S--H  & 1.3512 & 1.3497 & $+1.50$\\
$\mathrm{CH_2O}$ & C--O  & 1.2110  & 1.2100  & $+1.00$\\
\midrule
\multicolumn{4}{l}{Mean signed difference (m\AA{})} & $+0.38$\\
\multicolumn{4}{l}{Mean absolute difference (m\AA{})} & $0.85$\\
\multicolumn{4}{l}{Root-mean-square difference (m\AA{})} & $0.96$\\
\multicolumn{4}{l}{Maximum absolute difference (m\AA{})} & $1.50$\\
\bottomrule
\end{tabular}
\end{table}

\section{Conclusions}
We derived and implemented analytic nuclear gradients of the finite-order RI-DCM energy, including the derivatives of the three-center integrals and the auxiliary Coulomb metric together with the responses of the Hartree--Fock orbitals and orbital energies. For a fixed geometry and DCM order, backward differentiation yields the integral and orbital-energy adjoints required by all Cartesian components in one reverse pass through the doubles recursion. A single orbital Z-vector solve accounts for the occupied--virtual orbital response, replacing the coordinate-specific CPHF solves. Independently differentiated forward gradients and central energy differences are used as cross-checks of the backward implementation.

To reduce the ill-conditioning of the power-moment representation at high orders, we project the doubles operator onto a fully reorthogonalized Lanczos basis of the same Krylov subspace and include the nuclear-coordinate dependence of this basis in the gradient. The basis response is evaluated on smooth branches of fixed Krylov rank with a nonsingular projected operator. The backward Lanczos gradients agree with independent forward differentiation to the reported precision for one selected Cartesian component in each of eight molecules. For the eight components with finite differences, the backward values agree with the central energy differences within $4\times10^{-7}$ hartree/bohr in magnitude. For the selected H$_2$O component, the Lanczos gradient magnitude is stable to the displayed precision over DCM orders 14--20, whereas the power-moment value varies over those orders. In the single-thread hydrogen-chain benchmark, both representations give energy wall-time exponents close to six, and the measured gradient wall times are comparable over the fitted size range. Bond-stretch scans relate local RI-DCM--CCSD gradient differences near stationary points to shifts in the predicted bond lengths, as illustrated for H$_2$ and H$_2$O; across eight selected bonds optimized in cc-pVDZ, the mean absolute RI-DCM--CCSD bond-length difference is $0.85$~m\AA{}.

We will test how stochastic resolution of the identity (sRI) affects the cost and sampling error of the integral contractions and how that error propagates to the gradient in geometry optimization. We will also extend the moment formulation to excited states, including the response of the target state and its tracking as the geometry changes, particularly near closely spaced states.

\FloatBarrier
\section*{Data and Software Availability}
The tables and figures in this article report the gradient, timing, and geometry benchmarks. Appendix~\ref{app:validation_geometries} lists the Cartesian coordinates and the gradient components used for validation. The RI-DCM implementation used for these calculations can be accessed via the dcm-gradient branches of the libgmbpt repository in \href{https://www.q-chem.com/}{Q-Chem}. Its source code is not publicly available. We used \href{https://ase-lib.org/}{ASE} for the RI-DCM geometry optimizations and \href{https://pyscf.org/}{PySCF} for the independent CCSD calculations, with \href{https://geometric.readthedocs.io/}{geomeTRIC} for the CCSD geometry optimizations.

\section*{Acknowledgments}
We thank Westlake University for start-up funding and access to its high-performance computing facilities. W.D. acknowledges support from the National Natural Science Foundation of China (Grant No.~22361142829).

\appendix

\section{Connected moments and numerical scaling}
\label{app:cmx}

\subsection{Exact connected moments and CMX}
In the imaginary-time and connected-moments formulations~\cite{horn1984,cioslowski1987}, $H$ is the electronic Hamiltonian at fixed nuclear geometry and $|\Phi\rangle$ is a normalized trial state. The Taylor series about $t=0$ give
\begin{align}
 Z(t)&=\langle\Phi|e^{-tH}|\Phi\rangle=\sum_{m=0}^{\infty}\frac{(-t)^m}{m!}\mu_m, &\mu_m&=\langle\Phi|H^m|\Phi\rangle,\qquad \mu_0=1,\\
 E(t)&=-\frac{\dd}{\dd t}\ln Z(t)=\frac{\displaystyle\sum_{m=0}^{\infty}(-t)^m\mu_{m+1}/m!}{\displaystyle\sum_{m=0}^{\infty}(-t)^m\mu_m/m!}
 \label{eq:t_ratio}
\end{align}
If $|\Phi\rangle$ has nonzero overlap with the ground state, the exact function $E(t)$ tends to $E_0$ as $t\to\infty$. The Taylor expansions of $\ln Z(t)$ and $E(t)$ about $t=0$ define the connected moments $I_m$,
\begin{align}
 \ln Z(t)&=\sum_{m=1}^{\infty}\frac{(-t)^m}{m!}I_m,\\
 E(t)&=\sum_{m=0}^{\infty}\frac{(-t)^m}{m!}I_{m+1},\\
 I_{m+1}&=\mu_{m+1}-\sum_{k=0}^{m-1}\binom{m}{k}I_{k+1}\mu_{m-k} \quad(m\geq1),\qquad I_1=\mu_1
\end{align}
The $\mu_m$ are raw moments, whereas the $I_m$ are cumulants.

At CMX order $N\geq2$~\cite{cioslowski1987,knowles1987}, set $r=N-1$ and define
\begin{equation}
 \gamma_k=I_{k+1},\qquad M_{ij}=I_{i+j+1},\qquad i,j,k=1,\ldots,r
 \label{eq:cmx_matrix}
\end{equation}
Then
\begin{equation}
 E_{\mathrm{CMX}(N)}=I_1-\boldsymbol\gamma^T\mathbf M^{-1}\boldsymbol\gamma
 \label{eq:cmx}
\end{equation}
The highest required moment is $I_{2N-1}$. The energy is evaluated as $I_1-\boldsymbol\gamma^T\mathbf v$ after solving $\mathbf M\mathbf v=\boldsymbol\gamma$~\cite{higham2002}.

\subsection{Numerical recursion scaling}
Applying a positive scale $s$ to the doubles operator controls the size of intermediate tensors. At fixed geometry, replacing $\calL$ by $s\calL$ gives $\widetilde T^{(n)}=s^{n-1}T^{(n)}$ and $\widetilde J_m=s^{m-2}J_m$. With $D_s=\operatorname{diag}(s^{k-1})_{k=1}^r$,
\begin{equation}
 \widetilde{\boldsymbol\gamma}=D_s\boldsymbol\gamma,\qquad \widetilde{\mathbf M}=s D_s\mathbf M D_s .
\end{equation}
For a nonsingular moment system, $-s\,\widetilde{\boldsymbol\gamma}^{T}\widetilde{\mathbf M}^{-1}\widetilde{\boldsymbol\gamma}=-\boldsymbol\gamma^T\mathbf M^{-1}\boldsymbol\gamma$. Thus the energy is independent of $s$ in exact arithmetic on the nonsingular branch. Its total derivative also has no contribution from the variation of $s$. In the Lanczos representation, a positive $s$ leaves the Krylov subspace invariant in exact arithmetic and multiplies the projected operator by $s$. The energy prefactor cancels this factor at fixed rank.

\section{Doubles operator and gradient contractions}
\label{app:doubles}

\subsection{Integral and orbital-energy conventions}
We use the DCM doubles recursion of Ganoe and Head-Gordon~\cite{ganoe2023} in real canonical spin orbitals of a closed-shell HF reference. Occupied indices are $i,j,k,l$, virtual indices are $a,b,c,d$, and general indices are $p,q,r,s$. The occupied and virtual spin-orbital spaces have dimensions $o$ and $v$, respectively. The spin-orbital form retains the spin restrictions explicitly, with spin summation required for a spatial-orbital implementation. The physicists' antisymmetrized integrals and orbital-energy differences are
\begin{equation}
 g_{pqrs}=\langle pq\Vert rs\rangle=(pr|qs)-(ps|qr), \qquad \Delta_{ij}^{ab}=\epsilon_i+\epsilon_j-\epsilon_a-\epsilon_b
 \label{eq:eri}
\end{equation}
where $(pr|qs)$ is a chemists' Coulomb integral over spin orbitals. Let $P(ij)A_{ijab}=A_{ijab}-A_{jiab}$, and similarly for $P(ab)$.

The doubles operator is given in Eq.~\eqref{eq:L}.

\subsection{Forward tensor and moment derivatives}
Expanding Eq.~\eqref{eq:forward_compact},
\begin{align}
 T^{(n+1),x}_{ijab}
 &=-\Delta_{ij}^{ab}T^{(n),x}_{ijab}-(\Delta_{ij}^{ab})^x T^{(n)}_{ijab}\nonumber\\
 &\quad+\frac12\sum_{cd}\left(g_{abcd}T^{(n),x}_{ijcd}+g_{abcd}^xT^{(n)}_{ijcd}\right)\nonumber\\
 &\quad+\frac12\sum_{kl}\left(g_{ijkl}T^{(n),x}_{klab}+g_{ijkl}^xT^{(n)}_{klab}\right)\nonumber\\
 &\quad+P(ij)P(ab)\sum_{kc}\left(g_{kbjc}T^{(n),x}_{ikca}+g_{kbjc}^xT^{(n)}_{ikca}\right),
 \label{eq:forward_explicit}\\
 (\Delta_{ij}^{ab})^x&=\epsilon_i^x+\epsilon_j^x-\epsilon_a^x-\epsilon_b^x
\end{align}
Equation~\eqref{eq:forward_explicit} includes the responses of the orbital-energy differences and all three integral contractions. The initial condition is the integral derivative in Eq.~\eqref{eq:initial_derivative}.

The resulting intermediates enter the moment derivatives in Eq.~\eqref{eq:moment_forward}.

\subsection{Contributions from the doubles operator}
For an input $T^{(n)}$ held fixed in $(\dd\calL)T^{(n)}$, the orbital-gap term in Eq.~\eqref{eq:L} contributes
\begin{equation}
 -\sum_{ijab}\bar T^{(n+1)}_{ijab}T^{(n)}_{ijab}\, \dd\Delta_{ij}^{ab}
\end{equation}
at step $n$. Each such product contributes with a minus sign to the adjoints of $\epsilon_i$ and $\epsilon_j$ and with a plus sign to those of $\epsilon_a$ and $\epsilon_b$. The other terms in Eq.~\eqref{eq:L} give contributions to the virtual--virtual, occupied--occupied, and mixed integral blocks. The first term in Eq.~\eqref{eq:reverse_differential} accounts for the variation of $g_{\mathrm d}$. Summing these contributions gives the adjoints in Eq.~\eqref{eq:reverse_final}.

\section{Lanczos projection and its derivatives}
\label{app:lanczos}

\subsection{From the moment equation to a projected operator}
Within this appendix, $g$ denotes the initial tensor $g_{\mathrm d}$.

The real operator in Eq.~\eqref{eq:L} is self-adjoint on the antisymmetric doubles space. The even and odd moments are therefore written as
\begin{equation}
 J_{\ell+2}=\tfrac14\ip{g}{\calL^\ell g},\qquad \ell\geq0
 \label{eq:krylov_moments}
\end{equation}
At order $N$, the subspace is spanned by the first $r=N-1$ power vectors,
\begin{equation}
 \mathcal K_r=\operatorname{span}\{g,\calL g,\ldots,\calL^{r-1}g\}
 \label{eq:krylov_space}
\end{equation}
Set $y=\sum_{j=1}^r v_j\calL^{j-1}g$, where $v_j$ are the coefficients in Eq.~\eqref{eq:dcm_energy}. The moment equation $\mathbf M\mathbf v=\boldsymbol\gamma$ then becomes
\begin{equation}
 \ip{\calL^{i-1}g}{g-\calL y}=0\quad(i=1,\ldots,r), \qquad \Ec=-\tfrac14\ip{g}{y}
 \label{eq:moment_galerkin}
\end{equation}
The residual is orthogonal to $\mathcal K_r$, so $y$ is the Galerkin solution in that subspace. If $\calL$ is invertible, $-\tfrac14\ip{g}{y}$ approximates $-\tfrac14\ip{g}{\calL^{-1}g}$~\cite{golub2010}.

Substituting $y=\mathcal Q u$ gives Eq.~\eqref{eq:lanczos_energy}. The projected and moment formulas are equivalent when the power vectors are linearly independent and $\mathbf K$ is nonsingular. The factor $1/4$ retains the spin-pair normalization of the original moments. Forming $\mathbf K$ requires products through $\calL q_r$ and corresponds to moments through $J_{2N-1}$.

\subsection{Forward differentiation of the Lanczos recursion}
For a coordinate $x$, the first basis response is
\begin{equation}
 q_1^x=\frac{g^x-q_1\ip{q_1}{g^x}}{\|g\|_F}
 \label{eq:lanczos_q1_tangent}
\end{equation}
At subsequent steps, the operator application $v=\calL q_k$ has response $v^x=\calL q_k^x+\calL^xq_k$. Differentiating each Gram--Schmidt operation in Eq.~\eqref{eq:lanczos_mgs} gives
\begin{equation}
 h^x=\ip{q_j^x}{v}+\ip{q_j}{v^x},\qquad v^x\leftarrow v^x-h^xq_j-hq_j^x
 \label{eq:lanczos_mgs_tangent}
\end{equation}
The right-hand sides use the values before each update. After differentiating both passes in their original order, we differentiate the normalization to obtain
\begin{equation}
 \beta^x=\ip{q_{k+1}}{v^x},\qquad q_{k+1}^x=\frac{v^x-q_{k+1}\beta^x}{\beta}
 \label{eq:lanczos_normalize_tangent}
\end{equation}
These basis responses enter Eqs.~\eqref{eq:lanczos_projected_tangent} and~\eqref{eq:lanczos_forward_gradient}.

\subsection{Reverse differentiation of the Lanczos recursion}
The backward pass begins with Eqs.~\eqref{eq:lanczos_seeds} and~\eqref{eq:lanczos_projection_reverse}. To differentiate the RI contractions with respect to the parameters of $\calL$, we use $q_k$ as the input and $\sum_j\bar K_{jk}q_j$ as the adjoint of the output.

The basis construction is differentiated in reverse order, including both modified Gram--Schmidt passes. For the normalization $q=v/\|v\|_F$,
\begin{equation}
 \bar v\mathrel{+}=\frac{\bar q-q\ip{q}{\bar q}}{\|v\|_F}
 \label{eq:lanczos_normalize_reverse}
\end{equation}
For a projection with input $v$, $h=\ip{q_j}{v}$ and $w=v-hq_j$, the combined reverse rules are
\begin{align}
 \bar v&\mathrel{+}=\bar w-q_j\ip{q_j}{\bar w},\nonumber\\
 \bar q_j&\mathrel{+}=-h\bar w-v\ip{q_j}{\bar w}
 \label{eq:lanczos_mgs_reverse}
\end{align}
The operator application $v=\calL q_k$ then contributes
\begin{equation}
 \bar q_k\mathrel{+}=\calL^\dagger\bar v,\qquad \dd\Ec\big|_{\dd\calL}\mathrel{+}=\ip{\bar v}{(\dd\calL)q_k}
 \label{eq:lanczos_operator_reverse}
\end{equation}
Applying Eq.~\eqref{eq:lanczos_normalize_reverse} to $q_1=g/\|g\|_F$ adds the initial-normalization contribution to $\bar g$. The resulting adjoints act on $g$ and the parameters of $\calL$.

\subsection{Sensitivity to small projected eigenvalues}
Let $a_j$ and $\lambda_j$ be the orthonormal eigenvectors and nonzero eigenvalues of the symmetric matrix $\mathbf K$. The energy is
\begin{equation}
 \Ec=-\tfrac14\sum_j\frac{(a_j^T\mathbf b)^2}{\lambda_j}
 \label{eq:lanczos_poles}
\end{equation}
A small $|\lambda_j|$ amplifies the contribution of a direction with appreciable overlap with $\mathbf b$.

\section{RI and canonical orbital derivatives}
\label{app:ri_cphf}

\subsection{Three-index factors and the auxiliary metric}
The MO three-center derivative in Eq.~\eqref{eq:Bx} is
\begin{equation}
 A_{Q,pq}^x=\sum_{\mu\nu}C_{\mu p}C_{\nu q}A_{Q,\mu\nu}^x+\sum_{\mu\nu}\left(C_{\mu p}^xC_{\nu q}+C_{\mu p}C_{\nu q}^x\right)A_{Q,\mu\nu}
 \label{eq:Ax}
\end{equation}
The AO derivative $A_{Q,\mu\nu}^x$ includes the motion of both the orbital and auxiliary basis functions. The integral response follows from the four product-rule terms obtained by differentiating Eq.~\eqref{eq:ri_eri}.

For $V=U\operatorname{diag}(v_\alpha)U^T$ with $v_\alpha>0$, the spectral Fr\'echet derivative of $W=V^{-1/2}$ is~\cite{higham2008}
\begin{align}
 \mathscr D_W[E]&=U\left[K\circ(U^T\sym(E)U)\right]U^T,
 \label{eq:metric_frechet}\\
 K_{\alpha\beta}&=-\frac{1}{\sqrt{v_\alpha}\sqrt{v_\beta}(\sqrt{v_\alpha}+\sqrt{v_\beta})},\nonumber\\
 \sym(E)&=\tfrac12(E+E^T),\qquad W^x=\mathscr D_W[V^x]
 \label{eq:metric_kernel}
\end{align}

\subsection{Reverse propagation to AO quantities}
For each $p,q,r,s,Q$, the integral adjoint $\bar g$ gives the updates
\begin{align}
 \bar B_{Q,pr}&\mathrel{+}=\bar g_{pqrs}B_{Q,qs},& \bar B_{Q,qs}&\mathrel{+}=\bar g_{pqrs}B_{Q,pr},\nonumber\\
 \bar B_{Q,ps}&\mathrel{-}=\bar g_{pqrs}B_{Q,qr},& \bar B_{Q,qr}&\mathrel{-}=\bar g_{pqrs}B_{Q,ps}
 \label{eq:g_to_B}
\end{align}
These updates give $\bar B$ in Eq.~\eqref{eq:ri_pullback}. The spectral Fr\'echet map is self-adjoint under the Frobenius product, so the same map gives the reverse metric derivative.

For one auxiliary slice $A_Q^{\mathrm{MO}}=C^TA_Q^{\mathrm{AO}}C$, reverse transformation gives
\begin{align}
 \bar A_Q^{\mathrm{AO}}&=C\bar A_Q^{\mathrm{MO}}C^T,\\
 \bar C&=\sum_Q\left[A_Q^{\mathrm{AO}}C(\bar A_Q^{\mathrm{MO}})^T+(A_Q^{\mathrm{AO}})^TC\bar A_Q^{\mathrm{MO}}\right]
 \label{eq:C_pullback}
\end{align}

\subsection{CPHF response and the total nuclear gradient}
Differentiation of the HF equations gives the CPHF and overlap responses~\cite{pulay1969,pople1979}. With $FC=SC\epsilon$, $C^TSC=I$, and $C^x=CU^x$ in a complete MO basis, orthonormality requires
\begin{equation}
 U^x+(U^x)^T=-C^TS^xC
 \label{eq:pulay}
\end{equation}
Differentiation of the generalized eigenvalue equation gives
\begin{align}
 (\epsilon_p-\epsilon_q)U^x_{pq}&=\epsilon_q(C^TS^xC)_{pq}-(C^TF^xC)_{pq} \quad(p\ne q),\\
 \epsilon_p^x&=(C^TF^xC)_{pp}-\epsilon_p(C^TS^xC)_{pp}
 \label{eq:orbital_energy_response}
\end{align}
The Fock derivative $F^x$ includes the induced density response. The CPHF equation determines the occupied--virtual rotations. The canonical-orbital equations also determine the rotations within the occupied and virtual blocks when the relevant energy gaps are nonzero.

With all adjoints accumulated, the unscaled RI correlation derivative is
\begin{equation}
 \Ec^x=\sum_Q\ip{\bar A_Q^{\mathrm{AO}}}{(A_Q^{\mathrm{AO}})^x}+\ip{\bar V}{V^x}+\ip{\bar C}{C^x}+\sum_p\bar\epsilon_p\epsilon_p^x
 \label{eq:AO_gradient}
\end{equation}
The total gradient is $\EHF^x+\Ec^x$, with nuclear repulsion included in $\EHF^x$.

\section{Orbital Z-vector and relaxed densities}
\label{app:zvector}

\subsection{Integral and orbital adjoints in spatial orbitals}
We now use real RHF spatial orbitals. Let $C_o$ and $C_v$ contain the occupied and virtual orbitals, respectively, and define
\begin{equation}
 P=C_oC_o^T,\qquad F=h+\mathcal G[P],\qquad \mathcal G[D]=2J[D]-K[D]
 \label{eq:z_rhf_convention}
\end{equation}
Here $P$ is the one-spin density and $2P$ is the spin-summed HF density. The real RHF map $\mathcal G$ is self-adjoint under the Frobenius product.

Backward differentiation gives the adjoints $\bar B=\partial\Ec/\partial B$, $\bar\epsilon_p=\partial\Ec/\partial\epsilon_p$, and $\bar V$. The deterministic RI calculation evaluates $\bar\epsilon_p$ at fixed recursion scale. For a symmetric MO factor slice $B_Q$,
\begin{equation}
 \delta B_Q=U^TB_Q+B_QU,\qquad R=C^T\bar C=\sum_Q B_Q(\bar B_Q+\bar B_Q^T)
 \label{eq:z_orbital_pullback}
\end{equation}
The correlation-energy derivative is then
\begin{equation}
 \Ec^x=e_{\mathrm{int}}^x+\ip{R}{U^x}+\sum_p \bar\epsilon_p\epsilon_p^x, \qquad e_{\mathrm{int}}^x=\sum_Q\ip{\bar A_Q^{\mathrm{AO}}}{(A_Q^{\mathrm{AO}})^x}+\ip{\bar V}{V^x}
 \label{eq:z_primitive_diff}
\end{equation}

\subsection{Overlap transport and the coordinate response operator}
Let $O=\operatorname{diag}(1_o,0_v)$ be the occupied projector in MO coordinates. With the split in Eq.~\eqref{eq:z_transport}, the one-spin density derivative separates as
\begin{align}
 P^x&=P_s^x+\delta P[\kappa_{vo}^x],& P_s^x&=-\tfrac12 C(s^xO+Os^x)C^T,\nonumber\\
 \delta P[k]&=C_vkC_o^T+C_ok^TC_v^T
 \label{eq:z_density_transport}
\end{align}
Rotations within the occupied or virtual block do not change $P$. Substituting these density variations into the Fock derivative gives Eq.~\eqref{eq:z_fock_derivative}; its overlap-corrected CPHF right-hand side is defined in Eq.~\eqref{eq:z_rhs}. Differentiating the occupied--virtual canonical condition then gives Eq.~\eqref{eq:z_cphf}. With these independent amplitudes and the one-spin convention, $\mathbf A^T=\mathbf A$ for real RHF.

\subsection{Orbital-energy and canonicalization contributions to the source}
The right-hand side of the Z-vector equation includes contributions from the RI factors, orbital energies, and rotations within the occupied and virtual blocks. The energy derivatives and within-block rotations depend on the total Fock derivative. For $p\ne r$ in the same block with $\epsilon_p\ne\epsilon_r$,
\begin{equation}
 \kappa^x_{pr}=\frac{\tfrac12(\epsilon_p+\epsilon_r)s^x_{pr}-f^x_{pr}}{\epsilon_p-\epsilon_r},\qquad \epsilon_p^x=f^x_{pp}-\epsilon_p s^x_{pp}
 \label{eq:z_same_block}
\end{equation}
Introduce symmetric matrices $Q$ and $H^{(0)}$ by
\begin{align}
 Q_{pp}&=\bar\epsilon_p,& H^{(0)}&=-\tfrac14(R+R^T)-\operatorname{diag}(\epsilon_p\bar\epsilon_p),
 \label{eq:z_qh_diagonal}\\
 Q_{pr}=Q_{rp}&=-\frac{R_{pr}-R_{rp}}{2(\epsilon_p-\epsilon_r)},& H^{(0)}_{pr}&\mathrel{+}=\frac{(R_{pr}-R_{rp})(\epsilon_p+\epsilon_r)}{4(\epsilon_p-\epsilon_r)} \quad(p<r,\ \text{same block})
 \label{eq:z_qh_offdiagonal}
\end{align}
The mixed occupied--virtual blocks of $Q$ are zero. The update to $H^{(0)}_{pr}$ also applies to $H^{(0)}_{rp}$. Substituting Eq.~\eqref{eq:z_same_block} into Eq.~\eqref{eq:z_primitive_diff} and using the self-adjointness of $\mathcal G$ gives Eqs.~\eqref{eq:z_gradient_rotated} and \eqref{eq:z_eta}.

\subsection{Assembly with relaxed densities}
We use the solution of Eq.~\eqref{eq:z_equation} in Eq.~\eqref{eq:z_gradient_compact} and collect the coefficients of the explicit AO derivatives.

The relaxed one-electron coefficient is~\cite{scheiner1987,salter1989}
\begin{equation}
 D=CQC^T+\tfrac12(C_vzC_o^T+C_oz^TC_v^T)
 \label{eq:z_relaxed_fock}
\end{equation}
The coefficient of the overlap derivative in the MO basis is obtained from
\begin{align}
 H^{\mathrm{rel}}&=H^{(0)}-\tfrac12\bigl[OC^T\mathcal G[D]C+C^T\mathcal G[D]CO\bigr],\nonumber\\
 H^{\mathrm{rel}}_{ai}&\mathrel{-}=\tfrac14(\epsilon_a+\epsilon_i)z_{ai}, \qquad H^{\mathrm{rel}}_{ia}\mathrel{-}=\tfrac14(\epsilon_a+\epsilon_i)z_{ai}
 \label{eq:z_relaxed_overlap}
\end{align}
Then
\begin{equation}
 \Ec^x=e_{\mathrm{int}}^x+\ip{D}{h^x+\mathcal G^x[P]}+\ip{H^{\mathrm{rel}}}{s^x}
 \label{eq:z_corr_density_gradient}
\end{equation}
With $E_{\mathrm{nn}}$ the nuclear repulsion energy, the total gradient is
\begin{align}
 \EDCM^x={}&E_{\mathrm{nn}}^x+e_{\mathrm{int}}^x+\ip{2P+D}{h^x}+\ip{P+D}{\mathcal G^x[P]}\nonumber\\
 &-\ip{2C_o\epsilon_o C_o^T-CH^{\mathrm{rel}}C^T}{S^x}
 \label{eq:z_total_gradient}
\end{align}

\section{Geometries for the Cartesian-gradient validation}
\label{app:validation_geometries}
Table~\ref{tab:validation_geometries} lists the Cartesian coordinates used for the analytic gradient validation in Table~\ref{tab:gradient_routes}. Coordinates are in \AA{} in the standard orientations printed by Q-Chem, rounded to eight decimal places. Atoms with the same symbol are numbered in their displayed order. All eight geometries are neutral singlets.

\begin{table}[htbp]
\centering\small
\caption{Standard Cartesian coordinates of the validation geometries. The compared component is identified by atom and axis.}
\label{tab:validation_geometries}
\begin{tabular}{@{}llrrr@{}}
\toprule
Molecule & Atom & $x$ (\AA{}) & $y$ (\AA{}) & $z$ (\AA{})\\
\midrule
$\mathrm{H_2}$ & H$_1$ & 0.00000000 & 0.00000000 & 0.37070000\\
& H$_2$ & 0.00000000 & 0.00000000 & $-0.37070000$\\
\addlinespace
$\mathrm{H_2O}$ & O & 0.00000000 & 0.00000000 & 0.11298460\\
& H$_1$ & $-0.75410300$ & 0.00000000 & $-0.45193840$\\
& H$_2$ & 0.75410300 & 0.00000000 & $-0.45193840$\\
\addlinespace
$\mathrm{HCl}$ & H & 0.00000000 & 0.00000000 & $-1.22485000$\\
& Cl & 0.00000000 & 0.00000000 & 0.07205000\\
\addlinespace
$\mathrm{CO_2}$ & O$_1$ & 0.00000000 & 0.00000000 & $-1.19700000$\\
& O$_2$ & 0.00000000 & 0.00000000 & 1.19700000\\
& C & 0.00000000 & 0.00000000 & 0.00000000\\
\addlinespace
$\mathrm{NH_3}$ & N & 0.00000000 & 0.11444312 & 0.00000000\\
& H$_1$ & 0.93734693 & $-0.26703394$ & 0.00000000\\
& H$_2$ & $-0.46867346$ & $-0.26703394$ & $-0.81176625$\\
& H$_3$ & $-0.46867346$ & $-0.26703394$ & 0.81176625\\
\addlinespace
$\mathrm{BF}$ & B & 0.00000000 & 0.00000000 & $-0.81166500$\\
& F & 0.00000000 & 0.00000000 & 0.45092500\\
\addlinespace
$\mathrm{H_2S}$ & S & 0.00000000 & 0.00000000 & 0.10301563\\
& H$_1$ & $-0.96192841$ & 0.00000000 & $-0.82412500$\\
& H$_2$ & 0.96192841 & 0.00000000 & $-0.82412500$\\
\addlinespace
$\mathrm{CH_2O}$ & C & 0.00000000 & 0.00000000 & 0.52513475\\
& H$_1$ & 0.93987900 & 0.00000000 & 1.11261275\\
& H$_2$ & $-0.93987900$ & 0.00000000 & 1.11261275\\
& O & 0.00000000 & 0.00000000 & $-0.67200425$\\
\bottomrule
\end{tabular}
\end{table}

\bibliography{ref}

\end{document}